# Calibration-free fabric wearable motion capture across users and body scales

Rawan Omar[1,2], Jue Wang[1,2], Teresa Nguyen[1,3], Veronica Kushner[1], Yan Peng[1,2], Julie M Orlando[4,5], Laura A Prosser[4,6], Celia Reina[7], David Cereceda[8], Rebecca Kramer-Bottiglio[1,2,9,*]

[1]Department of Mechanical Engineering, Yale University, New Haven, Connecticut, USA

[2]Department of Mechanical and Aerospace Engineering, Princeton University, Princeton, New Jersey, USA

[3]Department of Computer Science, Yale University, New Haven, Connecticut, USA

[4]Division of Rehabilitation Medicine, Children’s Hospital of Philadelphia, Philadelphia, PA, 19104, USA

[5]Center for Epilepsy and Neurodevelopmental Disorders (ENDD), University of Pennsylvania Perelman School of Medicine and Children’s Hospital of Philadelphia, Philadelphia, PA, USA

[6]Department of Pediatrics, Perelman School of Medicine, University of Pennsylvania, Philadelphia, PA, 19104, USA

[7]Department of Mechanical Engineering and Applied Mechanics, University of Pennsylvania, Philadelphia, PA, 19104, USA

[8]Department of Mechanical Engineering, Villanova University, Villanova, PA, 19085, USA

[9]Lead contact

*Correspondence: rebecca.kramer@princeton.edu

## SUMMARY

Wearable motion-capture systems require subject-specific calibration and generalize poorly across users and body scales, limiting their use in daily life and across diverse users. We demonstrate calibration-free motion reconstruction using a scalable all-fabric sensing suit and a sensor-to-avatar mapping pipeline trained on multi-user data, incorporating subject-variability augmentation and an ensemble of machine learning models. Trained and tested on the same subject, the approach achieves a Fisher-z mean correlation of 0.93 across movements. Across four adults, leave-one-subject-out evaluation yields a Fisher-z mean correlation of 0.77 for unseen users without calibration, with accuracy increasing with increasing training subjects. We stress-test the approach on a toddler, representing an extreme anthropometric shift from the adult training population. Adult-trained models partially generalize to the toddler, while incorporating toddler training data yields a Fisher-z mean correlation of 0.63. The results establish a path toward wearable motion capture without per-user calibration or external infrastructure in real-world settings.

## KEYWORDS

wearable motion capture, calibration-free, smart garments, fabric capacitive sensors, soft sensors, cross-user generalization, temporal convolutional network, machine learning

## THE BIGGER PICTURE

Motion capture is fundamental to rehabilitation, sports science, human-robot interaction, and immersive technologies, yet most high-fidelity systems remain confined to specialized laboratories. Wearable alternatives offer the possibility of capturing movement in everyday settings but typically require each new user to undergo individualized calibration using a gold-standard, camera-based motion capture system. This dependence on laboratory calibration limits their scalability across large and diverse populations. We introduce the MoFabSuit, an all-fabric sensing garment paired with a machine learning pipeline that reconstructs upper-body motion in previously unseen users without individual calibration. By learning from multiple users, rather than calibrating to each new wearer, the system enables a person to put on the garment and immediately begin capturing their movement without cameras or external infrastructure. We demonstrate this capability across adults with different body dimensions, with reconstruction accuracy improving as more users are included in training. We further stress-test generalization across body scales by applying models trained on adults to a previously unseen toddler, representing extreme anthropometric differences between the training population and users. By eliminating the need for individual laboratory calibration, this approach opens the possibility of collecting human movement data at unprecedented scales, across diverse populations and everyday environments. Just as large-scale language datasets have transformed artificial intelligence, large-scale movement datasets could enable new models of human movement, with applications spanning rehabilitation, injury prevention, athletic performance, immersive technologies, and generative behavior.

## INTRODUCTION

Accurate human motion capture is fundamental for modelling, analysing, and reconstructing human motion in biomechanics,(1–4) sports training,(5, 6) rehabilitation,(7–9) gaming,(10) film production,(11) and human-robot interaction.(12–15) However, most high-fidelity motion capture systems remain confined to controlled laboratory environments.(16) Optical marker-based motion capture provides high precision but depends on costly infrastructure, careful calibration, and participant compliance, limiting long-duration sessions and unconstrained data collection.(17–19) These systems are affected when markers become obstructed from the cameras’ field of view, and they often require complex and time-consuming post-processing to correct and clean the collected data.(16, 20) Wearable alternatives, including inertial measurement unit (IMU)-based systems, improve portability but suffer from drift, rigid modules, and frequent recalibration requirements, constraining comfort and scalability in natural and daily-life settings.(21–23) Recent advances in soft robotics and fabric-integrated sensing demonstrate the potential of flexible and body-conformal systems for unobtrusive monitoring.(23–27) Fabric-based capacitive sensors have shown promise for wearable deformation sensing and motion tracking.(25, 28–32)

Despite advances in clothing-compatible solutions, existing fabric-based wearable motion capture remains limited in its ability to generalize to diverse new users. Because fabric strain and capacitive sensors respond to how a garment deforms on a body, the relationship between sensor signal and joint angle depends on body geometry and garment fit.(32, 33) Consequently, most approaches are optimized for specific body geometries, are designed and validated on individual users only and require redesign or per-user calibration when applied to individuals with different anthropometric and kinematic profiles.(34, 35) For example, our earlier textile suit was validated on a single wearer only and required both: its sensor layout was customized to that wearer’s body, and its joint-angle model was trained on that wearer’s own optical motion-capture data as a calibration step. (34) Recent capacitive garments have begun to track motion across users, (32, 36, 37) yet studies report a substantial drop in motion reconstruction accuracy for unseen users. (32) A wearable motion-capture system that generalizes across users would eliminate the need for individualized calibration at deployment, enabling motion capture across diverse populations and outside of specialized facilities.

Here, we introduce a calibration-free wearable motion-reconstruction approach that generalizes to previously unseen users without subject-specific calibration (Figure 1). We designed a Motion-capture Fabric-based Suit (MoFabSuit; Figure 1A) comprising 24 distributed capacitive sensors and custom acquisition electronics. The sensor pattern scales proportionally with body dimensions while preserving the sensor layout relative to the joints, enabling the same sensing architecture to be used across body sizes. The acquisition electronics sample all 24 sensors at 100 Hz, providing the temporal resolution needed to capture rapid and compound movements. Using the MoFabSuit with diverse wearers (Figure 1B), we developed a learning sensor-to-avatar mapping pipeline trained on multi-user movement data then reconstructs a new wearer's motion on an avatar from the garment signals alone (Figure 1C). The pipeline incorporates two critical elements that unlock calibration-free generalization. First, we employ subject-variability augmentation to expand the diversity of the training data. Second, we use a machine learning model ensemble that combines multiple learned models to optimize sensor-signal-to-joint-angle mappings across multiple evaluation metrics. The resulting pipeline constructs wearer motion as a simulated body representation. We systematically evaluate generalization across users by comparing within-user and cross-user motion reconstructions, including leave-one-subject-out validation and experiments varying the number of training users. We further test the limits of this generalization by transferring models trained on adults to unseen toddler users, representing extreme anthropometric differences and movement kinematics between the training and user populations. (38–44) The results show that reconstruction accuracy improves as the number and anthropometric diversity of training users increase, indicating that broader and more diverse training populations improve the ability of the learned mappings to generalize to new users.

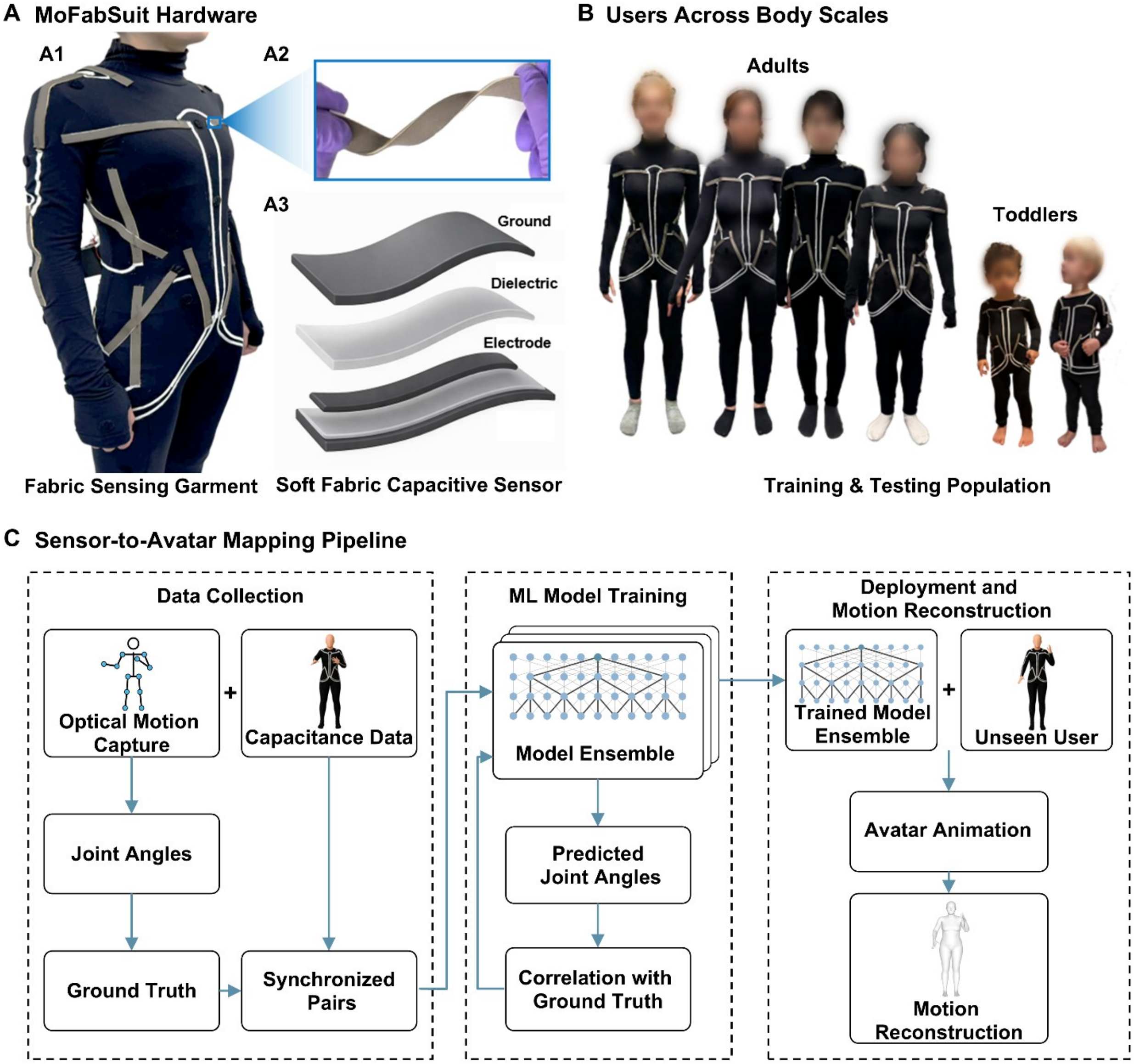

**Figure 1. Calibration-free motion reconstruction from one body-scalable fabric sensor layout and a sensor-to-avatar mapping pipeline trained on multiple users**

(A) Fabric-based sensing garment integrating distributed soft capacitive sensors. (A1) Wearable garment with embedded sensor network. (A2) Flexible fabric sensor demonstrating stretchability and conformability. (A3) Layered architecture of the soft capacitive sensor, comprising ground, dielectric, and electrode layers. (B) Training and generalization strategy. Models are trained on data from multiple users and evaluated on unseen users across body scales, including toddlers wearing proportionally scaled suits that preserve sensor layout and functionality.

(C) Sensor-to-avatar pipeline. Synchronized capacitance data and motion-capture joint angles (ground truth) from multiple users train a learned model ensemble. The trained model reconstructs motion of unseen users on an avatar from the suit alone, without optical motion capture or per-user calibration.

# RESULTS

## *System Architecture and Performance*

We designed the MoFabSuit as a garment system for upper-body motion reconstruction across body sizes (Figure 1A). The multilayer fabric sensor structure and placement are built on our earlier work. (29, 34) All other elements were developed in this study including sensors fabrication, a 24-sensor upper-body layout that scales proportionally with body dimensions, acquisition electronics rebuilt around the capacitive readout chip used previously, with an updated microcontroller, new firmware and codes, and the sensor-to-avatar mapping pipeline and the machine learning (ML) models. The MoFabSuit integrates multilayer fabric capacitive strain sensors embedded within a stretchable compression garment, 100 Hz signal acquisition, and an ML pipeline for reconstructing motion and joint kinematics from capacitance signals (Figures S1-S3). Together, the shared sensor layout and the multi-user pipeline enable calibration-free use for a new adult wearer. The layout removes the need to design sensor positions for each wearer, and the pipeline removes the need to record motion-capture data from that wearer and to calibrate the system to fit a model.

The response of the fabric capacitive sensors was first evaluated using controlled benchtop experiments with an Inductance, Capacitance, and Resistance (LCR) meter (Keysight E4980AL, BenchVue). The sensors output repeatable signals over cyclic stretching, with stable capacitance responses and consistent monotonic behavior under applied strain (movie S1). Minimal baseline drift was observed, with the baseline remaining within ~1% of its initial value over the recording period, indicating stable sensing performance during repeated deformation cycles. Importantly, signal characteristics remained consistent after integration into the garment, demonstrating that lamination and fabric interconnections did not degrade sensor performance (Figure S2).

The sensing network consists of 24 fabric-based capacitive sensors positioned along upper-body joints, including the shoulder, elbow, and torso, enabling continuous monitoring of body posture and motion (Figure 2A). Sensors are integrated directly into the garment to preserve flexibility and comfort while maintaining mechanical conformity with body movements. Signals from the distributed sensor network are acquired through onboard electronics and streamed wirelessly at 100 Hz.

Experiments were performed to evaluate sensor response on the garment. Right arm bending was recorded for 60 s and repeated for an additional 60 s (Figure 2B). Bland-Altman analysis shows that the differences between runs are centered around 0 pF, with most values distributed within approximately ±5 pF over a mean capacitance range of approximately 178-184 pF (Figure 2C). The corresponding time-series signals range approximately from 176 to 186 pF and exhibit strong overlap between runs, demonstrating high run-to-run reproducibility (Figure 2D, Figure S4). To further assess robustness, measurements were repeated across different days (Day 1 and Day 7) (Figure 2E). Bland-Altman analysis shows differences with a broader spread extending to approximately −10 to +2.5 pF over a mean capacitance range of 180-186 pF (Figure 2F). The corresponding time-series signals remain within approximately 175 to 190 pF, with similar amplitude and temporal patterns across days (Figure 2G, Figure S4), indicating stable performance despite variations in wearing conditions and environmental factors.

To further evaluate long-term sensing stability, the garment-integrated sensor network was characterized through prolonged baseline data acquisition (>30,000 acquisition cycles) and repeated motion cycles (Figure S5). Capacitance signals from all 24 sensors remained stable during prolonged baseline acquisition, while repeated motion cycles produced consistent periodic responses across the sensing network, supporting sustained sensing performance under repeated deformation.

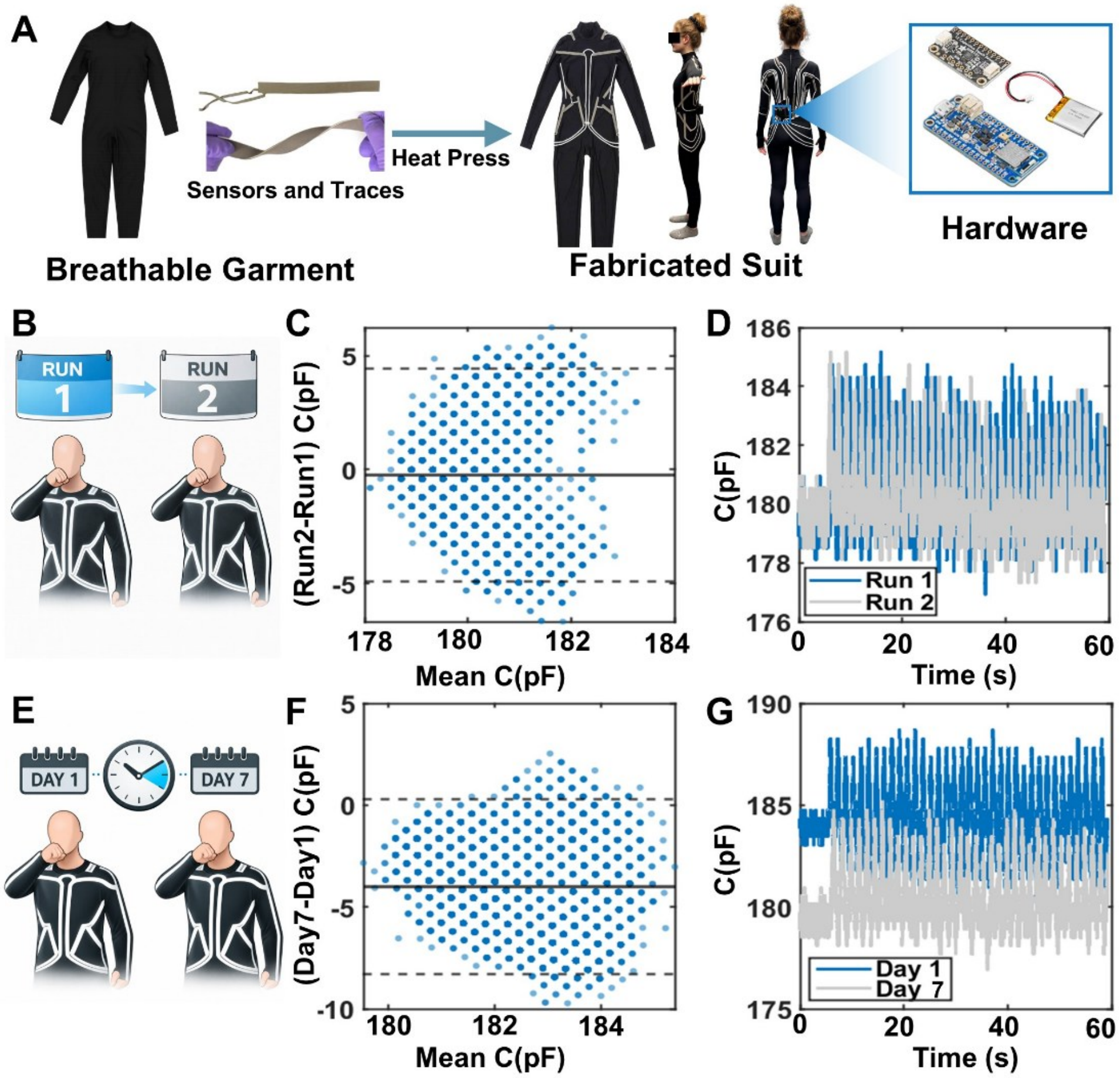

**Figure 2. Fabrication workflow and stability of the fabric sensing garment**.

(A) Fabrication of the MoFabSuit. A breathable base garment is fitted with laser-cut fabric sensors and conductive traces, adhered via heat pressing. The suit interfaces with compact data acquisition electronics.

(B) Run-to-run repeatability within the same session. The illustration was generated with AI tool and is explanatory only; it does not show data.

(C–D) Bland-Altman analysis and representative capacitance signals comparing Run 1 and Run 2, demonstrating consistent sensor response.

(E) Day-to-day repeatability across different measurement days. The illustration was generated with AI tool and is explanatory only; it does not show data.

(F and G) Bland Altman analysis and representative capacitance signals comparing Day 1 and Day 7, after 7 days, showing temporal stability of the sensor network.

### *Within-Subject Model Performance (1-to-1 user)*

Within-subject evaluation, in which the model is trained and tested on data from the same user (Participant A), established an upper-bound performance for the inference pipeline. Motion-reconstruction performance was evaluated across nine individual movement types (right and left arm bending, bicep curl, shoulder roll, air punch, hip bend, hip twist, walking in place, and running in place) (movie S1) and four combined sequences composed of these movements, recorded in 43 trials of approximately 60 s each. The MoFabSuit capacitance signals from the 24 sensors were recorded at 100 Hz and synchronized with optical motion-capture ground truth (Methods). For evaluation, one trial of each individual movement and one of each combined sequence (13 trials) were held out for testing, and the remaining 30 trials were used for training.

A temporal convolutional network (TCN) was used to map the 24-channel MoFabSuit capacitance signals to joint-angle trajectories. The predicted and ground-truth joint angles were represented using the skinned multi-person linear (SMPL) model, which generates articulated 3D human avatars for simulation (Methods; Figure S6). This mapping enables motion reconstruction from wearable sensor data without requiring optical motion capture at inference time.

The pipeline achieved an overall coefficient of determination ($R^2$) of 0.92, computed as the variance-weighted $R^2$ across the eleven tracked joints. Because $R^2$ quantifies the proportion of variance in continuous joint kinematics explained by the model, it provides a scale-independent measure of reconstruction fidelity across movements with different amplitudes and ranges of motion. Eleven of the thirteen movement classes achieved $R^2 \geq 0.79$, including air punch (0.95), bicep curl (0.94), and the shoulder-roll/air-punch combined sequence (0.94) (Table S1), demonstrating that the distributed capacitance patterns capture distinct kinematic signatures.

Using a range-of-motion (ROM)-normalized accuracy metric computed relative to the joint-specific range of motion, per-joint motion reconstruction achieved high accuracy across all movement types, with values predominantly ranging from ~77-99% across different joints and degrees of freedom (Figure 3A–I). Consistently high performance was observed across upper-body and torso motions (Figure 3J), including left arm bend, right arm bend, bicep curl, shoulder roll, air punch, hip bend, hip twist, walking, and running, demonstrating that the model accurately captures joint-level kinematics over the full range of motion. Time-resolved ROM accuracy was also assessed (Figure S7). Accuracy remained around 90% during combined upper-body actions, including arm bending followed by a bicep curl, and above approximately 85–90% during hip bending and twisting.

Time-resolved Pearson correlation (r) was used to assess whether predicted joint trajectories preserve the temporal structure of the ground-truth motion (Figure 3K-N, Figure S8, Table S2). Mean Pearson r values higher than 0.7 are observed across all individual movements, indicating strong agreement in motion dynamics. For combined movements, Pearson r remained high, ranging from 0.87 to 0.95 and demonstrating that the model preserves temporal continuity and transitions between actions without degradation in performance.

Reconstruction accuracy was further quantified using mean absolute error (MAE) (Figure S9 and Table S2). For individual movements, MAE values remain low, ranging approximately from ~3.6° to ~6.6°. For combined movement sequences, MAE remains within a comparable range ~4.2° to ~6.4°, indicating that increasing motion complexity does not substantially degrade reconstruction accuracy.

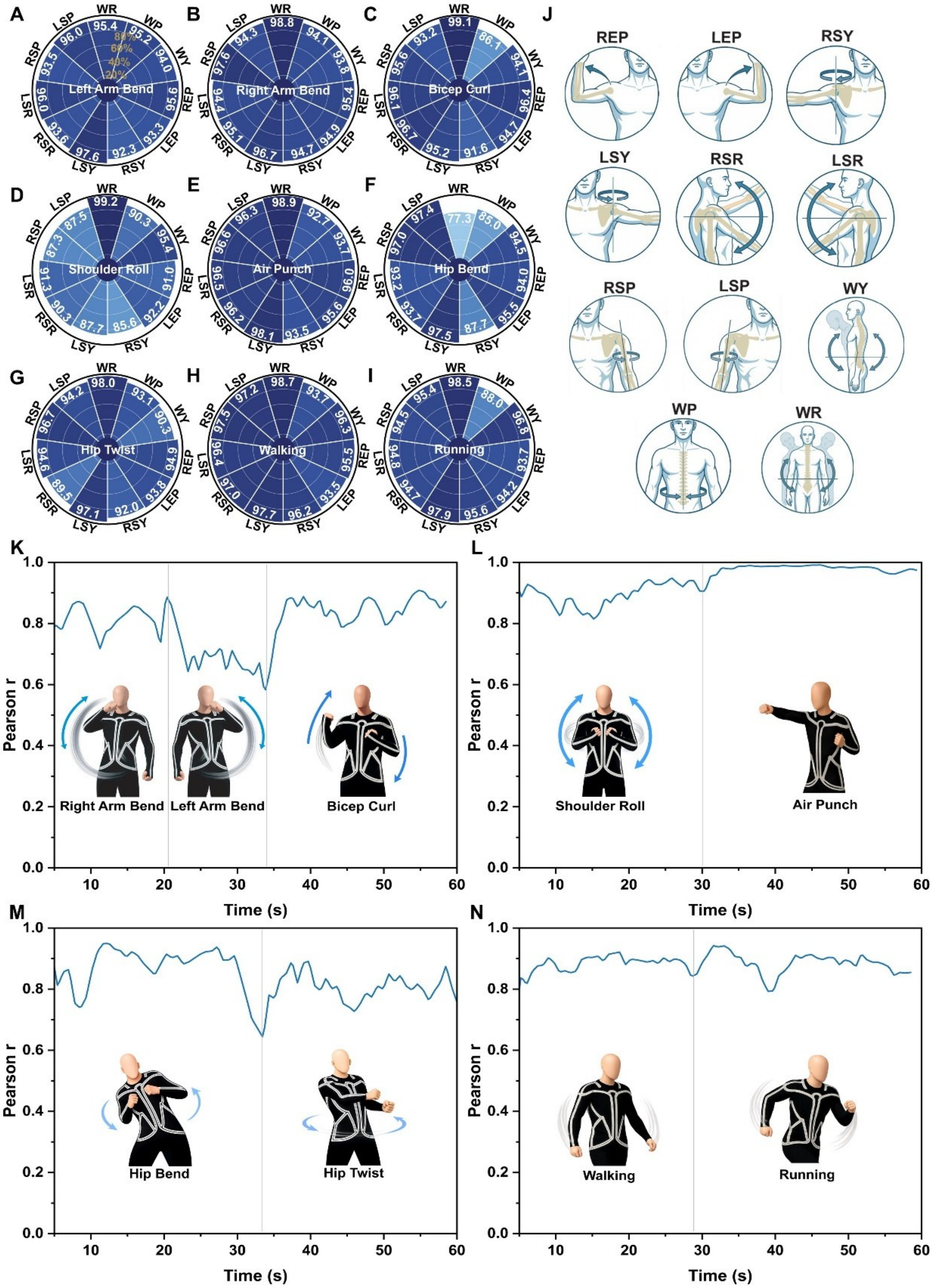

**Figure 3. Per-joint ROM-based motion reconstruction accuracy and Pearson correlation for within-subject evaluation**

(A–I) Polar plots showing reconstruction accuracy across different joints and degrees of freedom, evaluated using range of motion (ROM) for individual movements, including left arm bend, right arm bend, bicep curl, shoulder roll, air punch, hip bend, hip twist, walking, and running. Each axis corresponds to a specific joint motion, and values indicate reconstruction accuracy (%) across the ROM range.

(J) Schematic illustration of the evaluated joint motions and corresponding ROM directions. Abbreviations: REP, right elbow pitch; LEP, left elbow pitch; RSY, right shoulder yaw; LSY, left shoulder yaw; RSR, right shoulder roll; LSR, left shoulder roll; RSP, right shoulder pitch; LSP, left shoulder pitch; WR, waist roll; WP, waist pitch; WY, waist yaw. The illustrations were generated with AI tool and is explanatory only; they do not show data.

(K–N) Time-resolved Pearson r for representative motion sequences across different activities. The vertical lines indicate transitions between movements. The illustrations (insets; icons with the suit) were generated with AI tool and is explanatory only; they do not show data.

### *Cross-User Motion Reconstruction (2-to-1 user)*

Cross-user performance was evaluated by training on two participants (Participants B and C) and testing on a third unseen participant (Participant A) (Figure 4A). The three adult participants spanned heights of 155-175 cm, body masses of 46.72-61 kg, and corresponding variation in upper-body segment dimensions (Table S3). Motion reconstruction was performed using the sensor-to-avatar mapping pipeline approach described in the Methods (Figure S6).

Temporal agreement between reconstructed and ground-truth motion was assessed using Pearson r, as it captures similarity in motion patterns and timing independent of absolute magnitude. Across individual movements, mean Pearson r ranged from ~0.43 to 0.91 (Figure 4B-G). For combined movements, time-resolved correlation remained stable, typically ranging ~0.66–0.84 across multi-action sequences (Figure S10). ROM-normalized accuracy exceeded 80% (Figure S11), the $R^2$ for the unseen participant was 0.71 (Table S4) and mean absolute errors (MAE) ranged from ~6° to ~14° across movements (Figure S12).

Qualitative reconstructions show strong correspondence with ground-truth kinematics across users (Figure 4B-G, insets), using garment-based sensing without external motion capture or subject-specific calibration. The model further generalizes to unseen daily-life activities, including working on a laptop, drinking coffee, and building with blocks, despite not being included in the training set using the optical motion capture system (Figure 4H, movie S1), indicating that the learned mapping extends beyond the predefined movements and tasks used for training.

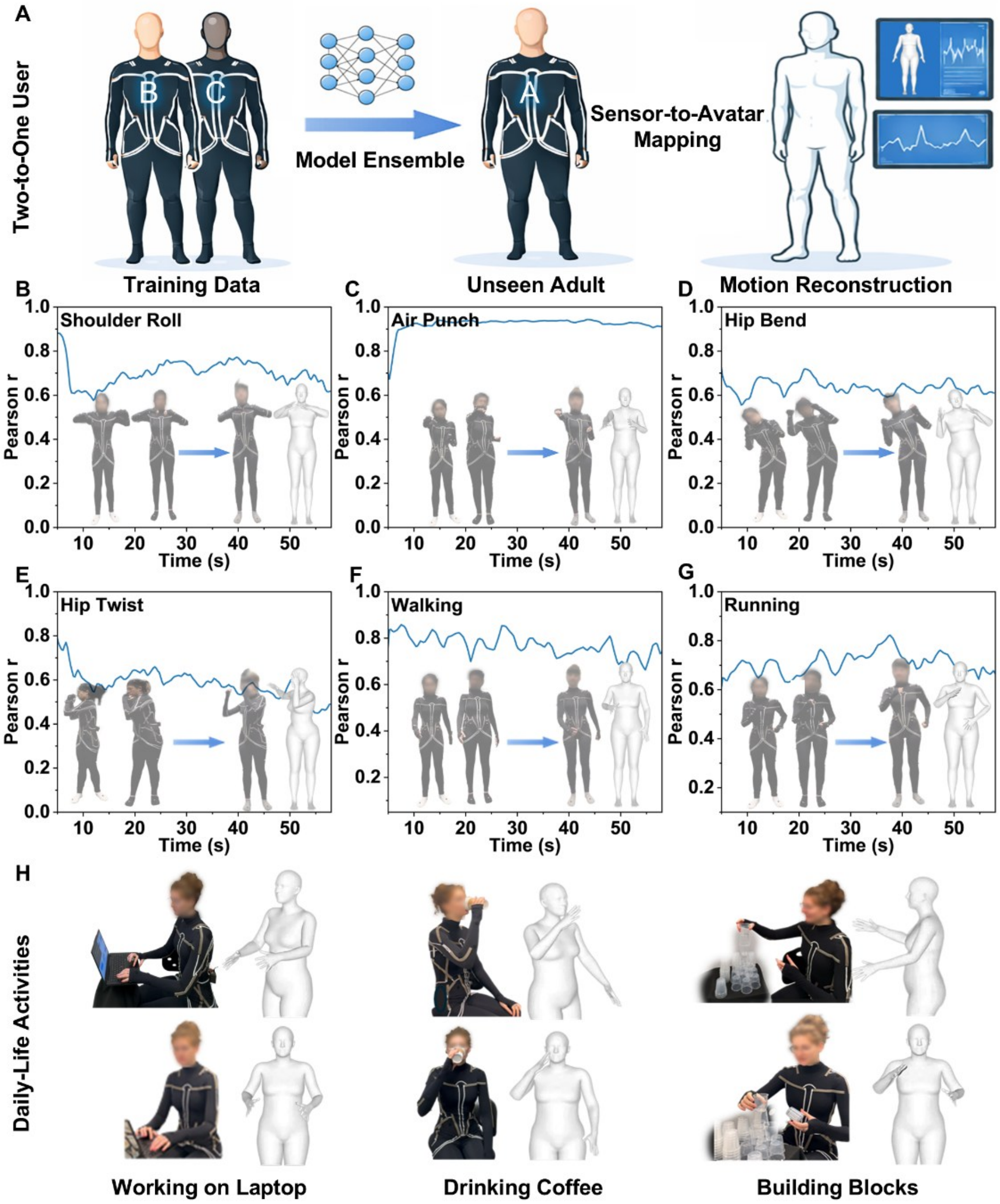

**Figure 4. Cross-user motion reconstruction (2-to-1 users)**

(A) Schematic of the cross-user evaluation. The model is trained on data from two users and tested on an unseen third user, without subject-specific calibration. The illustrations were generated with AI tool and is explanatory only; they do not show data.

(B-G) Time-resolved Pearson r between reconstructed and ground-truth motion for representative movements, including shoulder roll, air punch, hip bend, hip twist, walking, and running.

(H) Motion reconstruction of daily-life activities (working on a laptop, drinking coffee, and building blocks), showing generalization to natural, unstructured motions without subject-specific calibration or reliance on external motion capture data.

## *Cross-User Generalization and Scalability*

We next evaluated how training population size and body-scale diversity affect cross-user generalization (Figure 5A). For adult cross-user evaluation, models were trained on data from one, two, or three participants (Participants B, C, D) and tested on an unseen adult user (Participant A) (Table S3). We denote these configurations as 1A:1A*, 2A:1A*, and 3A:1A*, respectively, where * indicates an unseen user who is not part of the training population. The within-subject configuration (1A:1A) provided an upper-bound reference.

Across representative adult movements, time-resolved Pearson r ranged from ~0.50-0.92 (Figure 5B-G; Figure S13). Combined multi-action sequences exhibited similar temporal agreement, with mean correlations ranging ~0.67-0.83. Time-resolved ROM-normalized accuracy remained above 80% across movements, with consistently low MAE (Figure S14 and S15). The reconstructed motions preserved realistic kinematic structure across users, with representative movements shown in the insets of Figure 5B-G. The model also reconstructed everyday activities, including drinking from a cup and working on a laptop, which were not part of the predefined training movements (Figure 5H, movie S1).

Increasing the number of adult training participants improved performance on unseen users across multiple metrics. Leave-one-subject-out (LOSO) cross-validation across all four adults yielded a mean Pearson r of 0.67 (Fisher-z mean r = 0.77), with held-out participants ranging from 0.54 to 0.77 (Figure 5I). Across held-out participants, the mean Pearson r increased from 0.53 to 0.62 to 0.67 (Fisher-z = 0.64, 0.73 and 0.77) as the number of training adults increased from one to three, while MAE decreased from 15.8° to 13.6° to 12.2° (Figure 5I, J). For the specific configurations with Participant A held out, mean Pearson r increased from 0.70 with one training adult (1A:1A*) to 0.73 with two (2A:1A*) and remained at 0.73 with three (3A:1A*) (Figure S16), while Fisher-z means increased from 0.82 to 0.84 and 0.85. The within-subject reference (1A:1A) reached 0.87 (Fisher-z = 0.93). ROM-normalized accuracy increased from 84.8% to 89.2% and 89.7% across the corresponding 1A:1A*, 2A:1A*, and 3A:1A* configurations, compared with 94.2% within-subject. R2 increased from 0.68 to 0.71 and 0.72, compared with 0.92 within-subject (Table S4). Across all metrics, expanding the training population improved generalization to unseen adults without target-user calibration.

## *Stress-Testing Cross-User Generalization*

To test the limits of cross-user generalization, we evaluated the pipeline on a toddler wearing a proportionally scaled MoFabSuit (Figure S17), representing an extreme shift in body size, proportions, and movement patterns relative to the adult users. Toddler-inclusive configurations were initialized from the adult-trained model ensemble (Figure 5A; Methods).

Adult-only training transferred partially to the toddler user, with joint-specific Pearson (r) values revealing heterogeneous cross-scale transfer (Figure 5K). Large-amplitude arm motions transferred well from adult data; for example, the right shoulder pitch (RSP) reached Pearson r = 0.81 with adult-only training data and no toddler data (3A:1T*), approaching the within-subject toddler configuration value (1T:1T; r = 0.86). In contrast, waist joints showed lower transferability. Differences in garment fit, body proportions, and the smaller range of toddler motion may increase sensitivity to residual error. Adding toddler training data to the adult training data (3A+1T:1T) substantially improved reconstruction of these joints; for example, waist pitch (WP) Pearson r increased to 0.67. Mixed training also improved performance for some joints relative to toddler-only training, such as the right elbow pitch (REP), where Pearson r increased from 0.52 (for 1T:1T) to 0.60 (for 3A+1T:1T). These joint-level results indicate that the learned capacitance-to-kinematics mapping is shared across morphologies, while additional anthropometrically matched data improves performance for joints whose sensor-kinematic relationships differ most across body scales.

Overall motion reconstruction fidelity was highest and statistically indistinguishable for the two configurations that included toddler data in the training: the within-subject toddler configuration 1T:1T yielded a mean per-joint $r = 0.57$; and the mixed adult-plus-toddler configuration 3A+1T:1T yielded $r = 0.59$ (Figure 5L). The corresponding Fisher-z means were 0.63 for both configurations. Adult-only training (3A:1T*) yielded a Pearson r of 0.31 and a Fisher-z mean of 0.36. These metrics indicate partial preservation of the temporal movement but at a reduced amplitude fidelity. The MAE was 12.1° and 12.4° for the toddler-inclusive configurations (1T:1T and 3A+1T:1T), compared with 17.3° for adult-only training (3A:1T*) (Figure 5L, Figure S17). Qualitative reconstruction further demonstrated generalization beyond the laboratory to natural pediatric activities, including eating, drinking, playing with a toy, and interacting with a digital game, without external optical motion capture or user calibration (Figure 5M; movie S1).

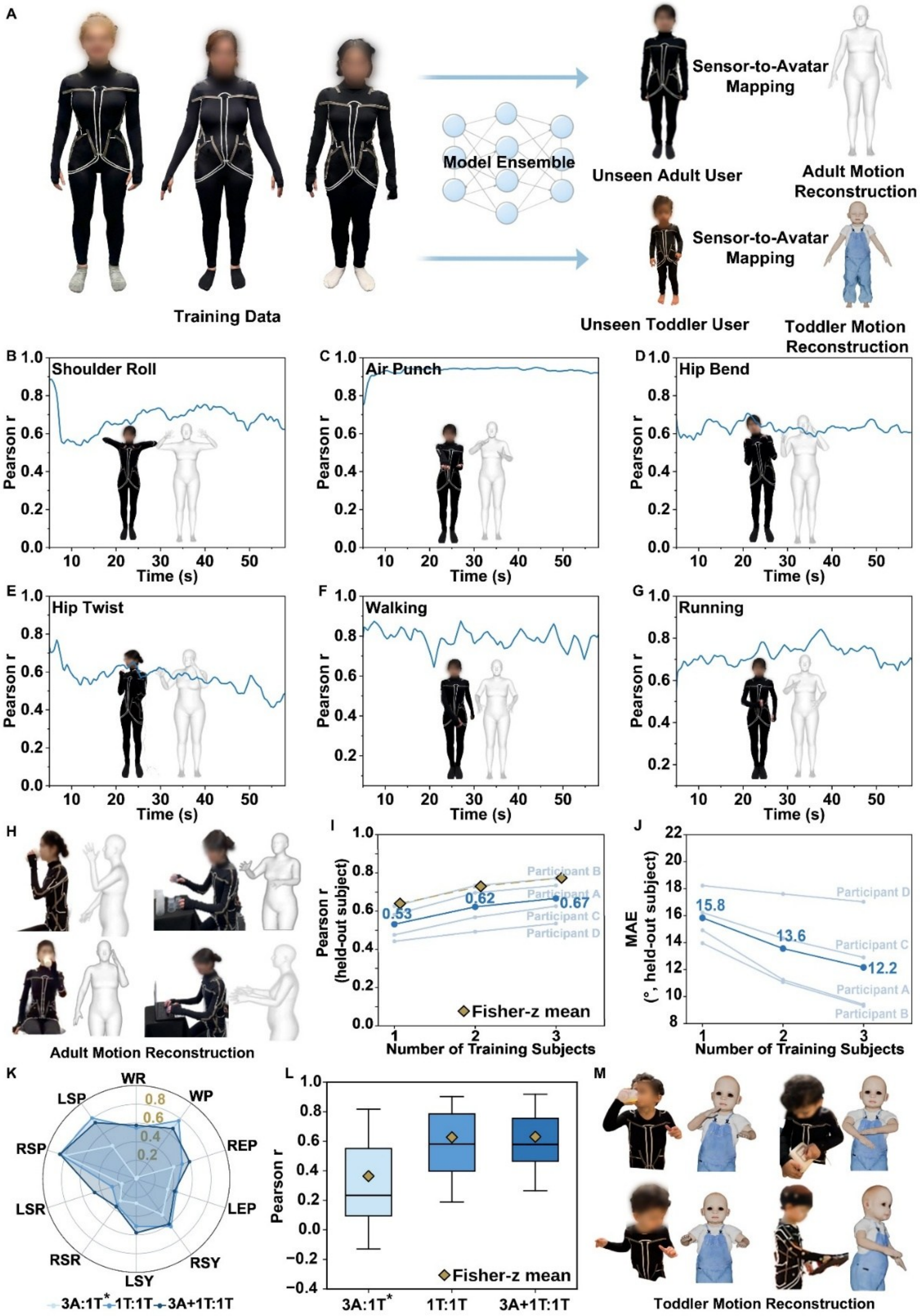

**Figure 5. Cross-user motion reconstruction and generalization**

(A) Schematic of the ensemble ML model and the sensor-to-Avatar Mapping pipeline showing training on multiple users and testing on unseen adult and toddler users.

(B-G) Time-resolved Pearson r between reconstructed and ground-truth motion for representative movements, including shoulder roll, air punch, hip bend, hip twist, walking, and running.

(H) Examples of reconstructed daily-life activities for adults.

(I) Leave-one-subject-out (LOSO) cross-validation across all four adult users, showing performance as the number of training users increases.

(J) MAE as a function of the number of adult training users.

(K) Per-joint Pearson r for the toddler training configurations. Each radar-chart axis represents one joint. (L) Distribution of per-joint Pearson r pooled across the held-out toddler configurations. Diamonds show Fisher-z means.

(M) Examples of toddler motion reconstruction during naturalistic activities. Abbreviations: 1A, one adult user included in training; 2A, two adult users included in training; 3A, three adult users included in training; 1T, one toddler user included in training and/or testing; configurations are denoted as [training participants: testing users]; * denotes unseen test user not included in training.

## DISCUSSION

We introduced a calibration-free approach to wearable motion reconstruction that combines a scalable all-fabric sensing suit with a multi-user sensor-to-avatar mapping pipeline incorporating subject-variability augmentation and a model ensemble. The pipeline reconstructed motion in unseen users without per-user calibration. As expected, accuracy was highest in the within-subject control configuration. Under cross-user evaluation, performance generally improved with the number of training users, although reconstruction accuracy remained sensitive to the composition of the training population. In our study, adult participants differed in overall body size and upper-body geometry, including height, body mass, limb length, shoulder width, and back length. However, given the small cohort, the observed relationships between training-set anthropometric composition and reconstruction performance should be interpreted as within-cohort trends rather than evidence of a general effect of anthropometric diversity. Larger cohorts spanning a broader range of body dimensions are needed to establish how anthropometric variation affects cross-user motion reconstruction.

Cross-user motion reconstruction achieved a mean Pearson correlation of 0.67 across held-out users, with Fisher-z averaging yielding 0.77. As the number of adult training users increased from one to three, the mean Pearson correlation increased from 0.53 to 0.67 (Fisher-z mean correlations increased from 0.64 to 0.77). For the held-out adult (Participant A), the three-adult model reached $r = 0.73$, Fisher-z = 0.85, ~90% ROM-normalized accuracy, and $R^2 = 0.72$. We further stress-tested generalization across substantial differences in body scale and developmental stage by reconstructing toddler motion using models trained on adult data, toddler data, or both. Combining adult and toddler training data yielded a mean correlation of $r = 0.59$ (Fisher-z = 0.63) for toddler motion reconstruction, versus $r = 0.31$ (Fisher-z = 0.36) with adult-only training. Although cross-user performance remained below within-subject accuracy (mean $r = 0.87$, Fisher-$z = 0.93$), these results demonstrate the feasibility of calibration-free motion reconstruction across unseen users and substantial anthropometric differences.

By enabling unobtrusive motion capture across diverse users and everyday environments, the MoFabSuit opens the possibility of collecting human movement data at unprecedented scales, with applications spanning rehabilitation, injury prevention, athletic performance, immersive gaming, and the development of large movement models for generative robotic behavior. Future work should investigate whether broader training populations can further improve accuracy, bringing fabric-based wearable motion capture closer to deployment across diverse users in unconstrained, real-world settings.

# METHODS

## *Garment and Fabric Sensor Design*

The MoFabSuit is a garment architecture developed in this study for upper-body motion reconstruction across users. It comprises a distributed layout of 24 fabric sensors, sensor and garment geometry that scale with body dimensions, and custom acquisition electronics. The individual sensing element structure and sensor placement follow the multilayer fabric capacitor construction that we reported previously, (29, 34). Each sensing element consists of two outer silver-based nylon conductive stretchable electrodes separated by stretchable nylon dielectric layers with an intermediate conductive electrode layer, forming a deformable fabric capacitor responsive to strain-induced geometric changes. All layers were laminated using breathable adhesive and heat pressing to preserve flexibility, breathability, and mechanical conformity (Figure S1). Sensors were patterned along primary upper-body joints (e.g., shoulder elevation, elbow flexion, and torso rotation) and laminated onto a stretchable compression garment, forming a distributed network of 24 fully fabric-based capacitive strain sensors to maximize kinematic sensitivity and posture mapping (Figure S3). The sensor and garment geometry were proportionally scaled for the toddler participant while preserving the sensing network layout, to maintain a consistent sensor topology across body sizes. In total, two garments (one adult size and one toddler size, 24 sensors each) were fabricated and worn in this study.

## *Electronics and Data Acquisition*

Sensors were interfaced through two 12-channel capacitive sensing units (MPR121) connected to a low-power microcontroller (Adafruit Feather nRF52840 Sense). The data-acquisition electronics were redesigned for this study: the capacitive readout chip of our earlier system (34) was retained, and the microcontroller and the acquisition firmware are new. The redesigned system samples all 24 sensors at 100 Hz (approximately 40 Hz for the 38 sensors of the earlier system), which provides higher temporal resolution for resolving capacitance variations associated with localized and compound body motions. Conductive fabric traces were used to maintain flexibility across the sensing network. All sensors shared a common grounding layer and were connected to the MPR121 input channels, communicating with the microcontroller via Inter-Integrated Circuit (I2C), using Serial Clock (SCL) and Serial Data (SDA). Data are streamed via Bluetooth Low Energy at 100 Hz. The system is powered by a 3.7 V LiPo battery. The electronic components are housed within a 3D-printed data acquisition enclosure positioned on the lower back of the garment, as shown in Figure 2A and Figure S3.

### *Data Collection and Processing*

Adult participants performed structured upper-body motion tasks while wearing the MoFabSuit (Table S3). The dataset consisted of synchronized MoFabSuit capacitance measurements and optical motion-capture ground-truth kinematics. Capacitance signals from the 24 garment-integrated sensors were acquired at 100 Hz, and ground-truth kinematics were recorded simultaneously with an optical motion-capture system (OptiTrack, Motive software with 39 optical marker skeleton) at 120 Hz. The two streams were temporally synchronized during preprocessing, and the motion-capture stream was resampled onto the 100 Hz sensor timeline, resulting in approximately 6,000 synchronized sensor-kinematic pairs per trial. The standardized protocol comprised nine individual movement types including right and left arm bending, bicep curl, air punch, shoulder roll, hip bending, hip twisting, and walking and running in place, and four combined-movement sequences. Each trial lasted approximately 60 s (60.3 ± 0.5 s). Individual movements were recorded in one to six trials per movement per participant and combined sequences typically twice. One participant (Participant D) contributed combined sequences only, plus an extended free and random movement recording. In total, the adult corpus comprised 116 recordings total approximately 735,000 synchronized time points and 17.6 million individual sensor measurements with each participant contributions of 10 to 43 recordings (around 96,000 to 259,000 time points). Exact per-participant, per-movement counts are given in Table S5. The joint angles were computed from segment quaternions via relative rotations, axis-angle conversion, and projection onto each joint's hinge axis. Eleven upper-body joint angles (waist yaw/pitch/roll, left/right shoulder pitch/roll/yaw, and left/right elbow flexion) served as the motion reconstruction targets. The data were split at the trial level, so that no temporally adjacent frames were shared between the training and the testing. For the within-subject (1-to-1 same user) experiment, one trial of each individual movement and of each combined sequence (13 trials) of Participant A was held out for testing and her remaining 30 trials formed the training set. For the generalized cross-user experiments with Participant A as the held-out user, all recordings of the training participants formed the training set, and her 29 test-session recordings formed the test set. For leave-one-subject-out validation, each of the four adults was held out in turn, and models were trained on every subset of one, two or three of the remaining participants. The test participant's data never entered training or the model selection.

In addition to the standardized movement protocol, supplementary recordings were collected during unconstrained and naturalistic activities using the MoFabSuit only, including free form/random movements and everyday tasks such as drinking from a cup and working on a laptop. These recordings had no motion-capture ground truth and were used only for qualitative evaluation of motion reconstruction under naturalistic conditions, demonstrating that the MoFabSuit operates on its own, without motion capture or other external infrastructure (movie S1).

For the toddler ground-truth data collection, a kid-friendly motion-capture room equipped with an immersive virtual-reality environment was used, displaying 2D and 3D images and interactive videos across three walls and the floor (BrainWorks facility, Wu Tsai Institute, Yale University). The toddler participant wore the proportionally scaled MoFabSuit while optical motion capture was acquired simultaneously as ground-truth kinematics. The recordings captured free natural movement encouraged by the interactive environment, in trials of varying duration, as well as constructive movements such as drinking from a cup, upper-body movements following the displayed videos, reaching for a tablet and playing an interactive game. Capacitance signals from all 24 garment-integrated sensors were captured at 100 Hz, resulting in 241,372 multichannel time points, corresponding to approximately 5.79 million individual capacitance readings. In parallel, the optical motion capture was recorded at 120 Hz (around 290,000 kinematic frames). The two streams were temporally synchronized, and the motion-capture stream was resampled onto the 100 Hz sensor timeline during preprocessing, pairing each sensor sample with the ground truth joint kinematics. Of these recordings, two (37,026 time points) formed a fixed test set and five, selected on validation performance (82,502 time points) formed the toddler training set for the toddler-inclusive configurations (1T:1T and 3A+1T:1T). Additional recordings were collected at home and in a laboratory setting without motion capture camera and were used solely for qualitative reconstruction demonstrations (Figure 5M, movie S1) and never as training data. Adult-to-toddler transfer models were trained on data from the adult participants with varying body geometries.

Additional garment-only recordings were collected in a home environment without optical motion capture to evaluate the system under unconstrained, naturalistic conditions outside the laboratory. These recordings included spontaneous movements and everyday activities and were used for garment-based motion reconstruction testing rather than ground-truth quantitative accuracy evaluation. All human-subject experiments were conducted under Yale and Children's Hospital of Philadelphia (CHOP) IRB approvals.

### *Sensor-to-Avatar Mapping Pipeline*

A sensor-to-avatar mapping pipeline was developed to reconstruct joint-angle trajectories from the distributed capacitance signals recorded by the MoFabSuit. Ground-truth joint kinematics were obtained from synchronized optical motion-capture and used as target outputs for supervised learning (Figure S6). In this pipeline, real-world fabric sensor measurements were mapped directly to simulation-compatible kinematic state variables, specifically joint angles, which were subsequently used for motion reconstruction.

Rather than relying on subject-specific calibration or manually designed reconstruction rules, the proposed model learns a data-driven mapping between high-dimensional capacitance patterns and joint-angle trajectories from synchronized sensor–kinematic datasets. The predicted joint states provide a shared kinematic representation that supports reconstruction across users and can be used directly to animate a digital avatar or biomechanical model. The pipeline links wearable sensing in the real world to simulation-based motion reconstruction using the textile garment as the only sensing interface.

### *Motion Capture to Joint-Angle Representation*

Motion capture marker data were converted into joint-angle representations using relative segment rotations derived from quaternion-based rotation matrices. Each body segment orientation was provided by the motion capture system as a unit quaternion and converted into a rotation matrix.

For a given joint, $\mathbf{R}_p \in \mathbb{R}^{3\times 3}$ denote the rotation matrix of the proximal segment and $\mathbf{R}_d \in \mathbb{R}^{3\times 3}$ denote the rotation matrix of the distal segment. The relative rotation between adjacent segments was computed as

$$\mathbf{R}_{\text{rel}} = \mathbf{R}_p^{\top}\mathbf{R}_d, \qquad (1)$$

where $\mathbf{R}_{\text{rel}}$ represents the orientation of the distal segment expressed in the proximal segment frame.

The relative rotation matrix $\mathbf{R}_{\text{rel}}$ was then converted into an axis–angle representation. From this, a rotation vector $\boldsymbol{\omega} \in \mathbb{R}^3$ was extracted, where the direction of $\boldsymbol{\omega}$ defines the rotation axis and its magnitude corresponds to the rotation angle.

For hinge-like joints such as the elbow, the scalar joint angle $\theta$ was computed by projecting the rotation vector onto a predefined anatomical hinge axis $\mathbf{a} \in \mathbb{R}^3$, expressed in the local segment frame:

$$\theta = \boldsymbol{\omega} \cdot \mathbf{a}. \qquad (2)$$

This projection isolates the rotational component aligned with the joint’s primary degree of freedom.

All computed joint angles were concatenated into a time-indexed vector,

$$\mathbf{A}(t) = [\theta_1(t), \theta_2(t), \ldots, \theta_n(t)], \qquad (3)$$

where $\mathbf{A}(t)$ denotes the joint-angle array at time $t$, and $n$ is the number of modeled degrees of freedom. This representation was used as the ground-truth motion signal and served as the target output for training the machine learning regression model.

### *Temporal Convolutional Network Regression Model*

Joint angle predictions were performed using temporal convolutional network (TCN) ML model.(45) In this model, $\boldsymbol{X} \in \mathbb{R}^{T\times C}$ denotes the capacitance recordings that contain T samples across C=24 sensors acquired at 100 Hz. The $\boldsymbol{Y} \in \mathbb{R}^{T\times J}$ denotes the corresponding joint angle array of the J=11 degree of freedom (DOF). This network produces the complete joint-angle trajectory each time step by learning a mapping of $f_{\boldsymbol{\theta}}: \boldsymbol{X} \mapsto \widehat{\boldsymbol{Y}}$. All DOF are then predicted from the shared temporal representation jointly. Each recording was pre-processed independently with no subject-specific calibration. Each sensor channel (c) was first clipped to its per-recording 1st to 99th percentile range and then each baseline was corrected using its per-recording temporal median:

$$\tilde{x}_c(t) = \text{clip}\ \ (x_c; (t); Q_{1\%}[x_c]Q_{99\%}[x_c]) - \underset{t'}{\text{median}}\ x_c(t') \qquad (4)$$

This same preprocessing framework was applied during both the training and test data.

As for the architecture of the model, the network included an input projection followed by residual blocks (L) with exponential increasing dilation, while the initial hidden representation was

$$\boldsymbol{h}^{(0)}(t) = \boldsymbol{W}_{\text{in}}\tilde{\boldsymbol{x}}(t), \tag{5}$$

The dilation factors are defined as $d_l = 2^{l-1}$ for $l = 1,2,\ldots,L$, giving $d_l \in \{1, 2, 4, \ldots, 2^{L-1}\}$, where L is the number of residual blocks.

Each residual block was defined:

$$\boldsymbol{u}^{(l)} = \mathcal{D}_p\left[\sigma\left(\text{GN}\left(\boldsymbol{W}_1^{(l)} *_{d_l} \boldsymbol{h}^{(l-1)}\right)\right)\right], \tag{6}$$

$$\boldsymbol{h}^{(l)} = \boldsymbol{h}^{(l-1)} + \mathcal{D}_p\left[\sigma\left(\text{GN}\left(\boldsymbol{W}_2^{(l)} *_{d_l} \boldsymbol{u}^{(l)}\right)\right)\right],\ l = 1, \ldots, L, \tag{7}$$

With $*_{d_l}$ denotes one-dimensional dilated convolution with kernel size of k=5, GN denotes group normalization, $\sigma$ denotes the Gaussian error linear unit (GELU) activation function and the $\mathcal{D}_p$ denotes the dropout with a probability (p) equal to 0.1. The predictions were generated using a pointwise output head:

$$\hat{\boldsymbol{Y}} = \boldsymbol{W}_{\text{out}}\boldsymbol{h}^{(L)} \tag{8}$$

Since each residual block consists of two convolutions, the nominal receptive field is defined as:

$$R = 1 + 2(k-1)\sum_{l=1}^{L} d_l = 1 + 2(k-1)(2^L - 1) \tag{9}$$

When k=5 and L= 6-8, this corresponds to R= 505-2041 samples or 5.05 to 20.41 seconds at a sampling rate of 100 Hz. For centered convolutions this corresponds to approximately $\pm 2.52$ to $\pm 10.20$ seconds of temporal context. The effective context within the training was additionally broadened by the length of the input window. This receptive field enables each prediction to integrate the temporal movement structure while preserving a fully convolutional backbone.

In order to promote the generalizability across subjects, each training window was transformed using a stochastic sensor space model of the inter-subject variability defined as:

$$\hat{x}_c(t) = g_c\, \tilde{x}_c\left(\tau(t)\right) + b_c + \delta_c(t) + \varepsilon_c(t) \tag{10}$$

With $g_c \sim \exp\left(\mathcal{N}\left(0, \sigma_g^2\right)\right)$, $\sigma_g = 0.15$, that is a per-channel multiplicative gain, and $b_c \sim \mathcal{N}(0, 0.2^2)$ is the offset of each channel, and the $\delta_c(t)$ is a smoothed random-walk baseline drift, and $\varepsilon_c(t) \sim \mathcal{N}(0, 0.05^2)$ is the additive sensor noise. The function $\tau(t)$ stands for the linear time shift with a scaling factor of $\mathcal{U}(0.85, 1.18)$. The same time shift was applied jointly to the sensors inputs and the joint angles. Then random channel dropout was used to simulate partial sensor failure and was applied by zeroing one or two sensors with probability of 0.3 for each training window. The training included a robust amplitude-reconstruction term, an explicit correlation term and a temporal velocity term defined as:

$$\mathcal{L} = \mathcal{L}_{\mathrm{H}}\left(\widehat{\boldsymbol{Y}}, \boldsymbol{Y}\right) + \lambda_r \frac{1}{J} \sum_{j=1}^{J} \left(1 - r_j\right) + \lambda_v \mathcal{L}_{\mathrm{H}}\left(\Delta, \widehat{\boldsymbol{Y}} \Delta \boldsymbol{Y}\right) \tag{11}$$

With $\mathcal{L}_{\mathrm{H}}$ denotes Huber loss under a threshold of $\delta = 0.1$, $\lambda_r = \lambda_v = 0.5$, and $\Delta$d denotes the first temporal difference. The per joint Pearson r was calculated for each training window as:

$$r_j = \frac{\sum_t \left(\hat{Y}_{tj} - \bar{\hat{Y}}_j\right)\left(Y_{tj} - \bar{Y}_j\right)}{\sqrt{\sum_t \left(\hat{Y}_{tj} - \bar{\hat{Y}}_j\right)^2} \sqrt{\sum_t \left(Y_{tj} - \bar{Y}_j\right)^2}} \tag{12}$$

Where $\hat{Y}_{tj}$ and $Y_{tj}$ denote the predicted and ground-truth angles of joint j at time step t, where t = 1, …, T. $\bar{\hat{Y}}_j$ and $\bar{Y}_j$ denote their respective temporal means.

The correlation term optimized the temporal-pattern fidelity while the velocity and Huber terms constrained both the movement dynamics and the reconstruction amplitude. For optimizing and model selection, the models were trained using AdamW optimization algorithm with a learning rate of $3 \times 10^{-4}$ , a weight decay of $10^{-4}$, a batch size of 64 and cosine-annealing learning rate scheduling. The training window included 400 to 800 samples. Data were split at the recording level into training, validation, and test sets. The test sets were defined for each experiment before training (see section Data Collection and Processing): 13 of the 43 trials in the within-subject experiment, and the held-out participant's recordings in the cross-user experiments. Of the remaining recordings, 85% were used for training and 15% for validation, stratified by subject. The validation set was used for model selection and early stopping, with a patience of 25 epochs and mean validation Pearson r as the selection criterion. Test data were never used during training or model selection for all adult configurations. For ensembling the final reconstruction model averaged the outputs of M=6 independently trained networks across three architectural configurations and multiple random seeds:

$$\widehat{\boldsymbol{Y}}_{\mathrm{ens}} = \frac{1}{M} \sum_{m=1}^{M} f_{\boldsymbol{\theta}_m}(\boldsymbol{X}),\ M = 6 \tag{13}$$

Training all six ensemble members required around six minutes on a single consumer-grade GPU. All adult configurations use this TCN ensemble alone. For the toddler configurations, the final prediction was a fixed 2:1 weighted average of a per-joint gradient-boosted baseline and the TCN ensemble, whose members were initialized from the adult-trained networks and fine-tuned (with learning rate $10^{-4}$). This combination was more robust than either model alone at this data scale and was applied uniformly across all toddler experiments. Before computing amplitude-dependent metrics (MAE, RMSE, $R^2$, and ROM-normalized accuracy), predicted joint-angle trajectories were passed through a per-joint linear output correction (gain and offset) estimated on the validation-split predictions of the training subjects only. The held-out test recordings were never used to fit this correction, and in the cross-user evaluations no data from the test user entered it in any form. Because a per-joint linear transformation cannot change the Pearson correlation, all reported correlation values are unaffected.

For post-processing, the predicted joint-angle trajectories were smoothed by a second-order Butterworth low-pass filter with a cutoff frequency of $f_c = 2.5\ Hz$ at a sampling frequency of 100 Hz. The squared-magnitude response of the filter was defined as:

$$|H(f)|^2 = \left[1 + \left(\frac{f}{f_c}\right)^4\right]^{-1} \tag{14}$$

Because forward–backward filtering is non-causal, real-time implementation would require causal or fixed-latency filtering. The TCN backbone was selected experimentally by comparing 11 model configurations: the dilated TCN, its six-member ensemble, and nine alternatives, namely a per-frame multilayer perceptron (MLP), a short-window convolutional network (CNN), gradient-boosted decision trees (GBDT) evaluated with and without temporal features, a recurrent network (BiLSTM), attention-based architectures (Conformer and a hybrid TCN-Transformer), a structured state-space model (S4D) and a gated convolutional network (Gated-SE TCN). All models were trained on the same data and scored with the same evaluation procedure (Figure S18, Table S6). At the scale of the current dataset the dilated TCN ensemble outperformed all the evaluated models and averaging the predictions of the six ensemble members provided an additional improvement.

### *SMPL-Based Reconstruction in Blender*

For qualitative visualization, the predicted joint-angle trajectories were imported into Blender and used to drive an SMPL-compatible skeletal armature. Each predicted joint variable was assigned to a predefined armature bone together with its corresponding local rotation axis and sign convention. The mapped upper-body degrees of freedom included shoulder pitch, roll, and yaw; elbow pitch; and waist pitch, yaw, and roll. Shoulder pitch, roll, and yaw were mapped to the left and right shoulder bones, elbow pitch was mapped to the corresponding elbow bones, and waist pitch, yaw, and roll were mapped to the spine bone. For each frame, the predicted angle of each joint was written to the corresponding local Euler rotation channel of the target bone after applying the predefined sign convention to align the predicted kinematic convention with the SMPL armature convention.

Bone rotations were represented in local XYZ Euler coordinates, and the armature pose was updated frame by frame from the input CSV sequence. If root-orientation quaternion channels were present in the input file, they were assigned directly to the pelvis bone; otherwise, the pelvis was kept at the identity orientation. Because the current sensing and learning pipeline reconstructed upper-body motion only, lower-body degrees of freedom were held fixed during animation to maintain stable and visually consistent rendering.

The resulting articulated motion was keyframed in Blender and rendered at 120 frames per second using a fixed camera view. The rendered frame sequences were then assembled into MP4 videos using FFmpeg.

This stage was used for qualitative visualization only and was not part of the learning model or quantitative evaluation pipeline.

## ***Motion Evaluation Metrics***

Model performance was evaluated using different statistic metrics ROM-normalized accuracy and absolute angle-based metrics, and Pearson r to capture complementary aspects of reconstruction quality.

### ROM-Normalized (Movement-Level) Accuracy

To compare the motion reconstruction quality across the joints and movements with the different motion amplitudes, the absolute errors are normalized via the range of motion (ROM) of each joint. For each joint (j), the $\mathrm{ROM}_j = max_t\ \theta j(t) - min_t\ \theta j(t)$ is computed from ground-truth angles that are pooled over all the test sequences of the configurations, resulting in a wide ROM per joint for a single test set. This common denominator makes the scores comparable across the movements and prevents the movements that barely articulate a joint from being penalized by a near-zero denominator. Degenerate ROMs are floored at 10-6 rad. The time-resolved normalized error and accuracy score are defined as:

$$E(t) = \frac{1}{J} \sum_{j=1}^{J} \frac{|\hat{\theta}_j(t) - \theta_j(t)|}{ROM_j}, S(t) = 100.\left(1 - E(t)\right) \tag{15}$$

While S(t) clipped to range [0,100]. The time-resolved accuracy figures display this raw per-frame score. For the per-joint rose plots, the normalized error is averaged over each movement’s frames.

### Absolute Angle Accuracy

Absolute angle accuracy was evaluated directly on joint angles (in degrees), providing interpretable physical error metrics. With prediction $\hat{\theta}_j(t)$ and ground truth $\theta_j(t)$ for joint j at time t, the pointwise error is:

$$e_j(t) = |\hat{\boldsymbol{\theta}}_{\mathrm{j}}(t) - \boldsymbol{\theta}_j(t)| \tag{16}$$

Per joint mean absolute error (MAE) and overall root mean squared error (RMSE) across all joints and time points are defined as:

$$MAE_j = \frac{1}{N} \sum_{t=0}^{N-1} |e_j(t)| \tag{17}$$

$$RMSE = \sqrt{\frac{1}{JT}\sum_{j=1}^{J}\sum_{t=1}^{T}(e_j(t))^2} \qquad (18)$$

Where RMSE emphasizes large errors and the ratio RMSE/MAE characterizes the tail weight of the error distribution.

Coefficient of Determination ($\boldsymbol{R^2}$)

The overall $R^2$ was computed with per-joint mean $\bar{\theta}_j = \frac{1}{T}\sum_{t=1}^{T}\theta_j(t)$ as:

$$R^2 = 1 - \frac{\sum_{j=1}^{J}\sum_{t=1}^{T}(\theta_j(t) - \hat{\theta}_j(t))^2}{\sum_{j=1}^{J}\sum_{t=1}^{T}(\theta_j(t) - \bar{\theta}_j)^2} \qquad (19)$$

Equivalent to the variance-weighted average of per-joint $R^2$. where $\theta_j(t)$ and $\hat{\theta}_j(t)$ are the ground-truth and predicted angles of joint j at time t. J is the number of joints, and T is the number of samples in the evaluated sequence.

### *Threshold-Based Accuracy*

The percentage of samples within the angular tolerance ($T_k$) was calculated as:

$$\text{Acc}_j(T_k) = 100 \cdot \frac{1}{N}\sum_{t=1}^{N}\mathbf{1}\left(|e_j(t)| \leq T_k\right), \qquad (20)$$

While the time-resolved variant was defined as:

$$\text{OverallAcc}(t; T_k) = 100 \cdot \frac{1}{J}\sum_{j=1}^{J}\mathbf{1}\left(|e_j(t)| \leq T_k\right). \qquad (21)$$

The thresholds of $T_k = 5^\circ$ and $10^\circ$ were used.

Pearson Correlation (r) -Temporal Similarity

To evaluate whether predicted trajectories preserve the temporal structure of motion, Pearson r was computed for each joint:

$$r_j = \frac{\sum_t (\hat{\theta}_j(t) - \bar{\hat{\theta}}_j)(\theta_j(t) - \bar{\theta}_j)}{\sqrt{\sum_t (\hat{\theta}_j(t) - \bar{\hat{\theta}}_j)^2} \sqrt{\sum_t (\theta_j(t) - \bar{\theta}_j)^2}} \qquad (22)$$

Here $\bar{\theta}_j$ is the per-joint temporal mean of the ground truth, and $\bar{\hat{\theta}}_j$ is the corresponding mean of the prediction. This metric captures waveform similarity independently of scale and offset.

To account for residual temporal misalignment between the sensor and motion-capture streams, a lag-compensated version was computed using a single lag shared by all joints within a sequence of:

$$r_j(k) = \mathrm{corr}\left(\hat{\theta}_j(t), \theta_j(t + k)\right), \quad k \in [-K, K], \qquad (23)$$

$$k^* = \underset{k \in [-K, K]}{\arg\max} \; \frac{1}{J} \sum_{j=1}^{J} r_j(k), \quad (24)$$

$$r_j^* = r_j(k^*), \quad (25)$$

where the K is defined as:

$$K = f_s T_{\max} \qquad (26)$$

The sensor sampling rate was $f_s = 100 \text{ Hz}$, and the maximum allowable temporal offset was $T_{\max} = 1 \text{ s}$, giving $K = 100$ samples. The lag compensates for residual synchronization offsets between the sensor and motion-capture streams and was selected separately for each test sequence. The selected lags were typically small, with a median of approximately 50 ms. Sharing a single lag across joints prevents joint-specific alignment from artificially inflating the correlations.

## Aggregation of Correlation Coefficients

Since Pearson correlation coefficients (r) are not additive, the averages of r across joints, trials, or movements were computed using the Fisher z-transformation. In this approach, each r coefficient was transformed as:

$$z = \operatorname{arctanh}(r) \qquad (27)$$

averaged in $z$-space:

$$\bar{z} = \frac{1}{N}\sum_{i=1}^{N} \operatorname{arctanh}(r_i), \tag{28}$$

and back-transformed as:

$$\bar{r} = \tanh(\bar{z}). \tag{29}$$

Arithmetic means of $r$ are reported with the Fisher-$z$ means for continuity with the per-sequence analyses. Because the arithmetic mean is biased toward zero relative to the Fisher-$z$ mean, the reported arithmetic values represent the conservative lower bounds. Both arithmetic and Fisher-z means are presented in the main text.

### *Dynamic Time Warping (DTW)*

To evaluate similarity under temporal warping, Dynamic Time Warping (DTW) was used. Given predicted $\hat{\theta}_j(t)$ and ground truth $\theta_j(t)$:

$$D_j = \min_{\pi} \sum_{\ell=1}^{L} \left(\hat{\theta}_j(i_\ell) - \theta_j(k_\ell)\right)^2, \tag{30}$$

With $D_j$ denotes the DTW distance for joint $j$. The reported DTW metric is then computed as

$$\mathrm{DTW}_j = \sqrt{D_j}. \tag{31}$$

Trajectories were z-score normalized before alignment, making DTWj a measure of waveform-shape dissimilarity independent of amplitude and offset, and the warping path was constrained to a Sakoe-Chiba band of half-width 0.1·N samples.

Here, $\pi$ denotes the DTW alignment path, defined as the sequence of matched index pairs

$$\pi = \{(i_\ell, k_\ell)\}_{\ell=1}^{L}, \tag{32}$$

Where $i_\ell$ is an index in the predicted trajectory and $k_\ell$ is the corresponding index in the ground-truth trajectory. For example, for the waist-yaw joint, DTW compares the predicted angle sequence $\hat{\theta}_{\text{waist yaw}}(t)$ with the corresponding ground-truth motion-capture sequence $\theta_{\text{waist yaw}}(t)$. If the predicted sequence contains four samples and the ground-truth sequence contains five samples, one possible alignment path is

$$\pi = \{(1,1), (2,2), (3,3), (3,4), (4,5)\}. \tag{33}$$

This alignment indicates that predicted sample $1$ is matched with ground-truth sample $1$, predicted sample $2$ is matched with ground-truth sample $2$, predicted sample $3$ is matched with ground-truth samples $3$ and $4$, predicted sample $4$ is matched with ground-truth sample $5$. The DTW objective minimizes the cumulative squared error across all valid alignment paths $\pi$.

### *Ethics statement*

This study was approved by Yale IRB committee with reference number 2000041377, and CHOP IRB: IRB 21-018449. Informed consent was obtained from all adult participants and from the parent or legal guardian of toddlers.

### *Lead contact*

Requests for further information and resources should be directed to and will be fulfilled by the lead contact, Rebecca Kramer-Bottiglio (rebecca.kramer@princeton.edu).

### *Data and code availability*

The code and datasets supporting this study will be made available upon publication of the peer-reviewed article, subject to applicable ethical and data-sharing restrictions.

## SUPPLEMENTAL INFORMATION

The supplemental figures, tables, and video referenced in this manuscript are not included in this preprint and are intended to accompany the peer-reviewed publication.

## ACKNOWLEDGMENTS

RO acknowledges postdoctoral support from the Rothschild Fellowship, Schmidt Sciences, the AAUW International Research Fellowship, and the VATAT Postdoctoral Fellowship. RKB acknowledges support from the National Science Foundation's Alan T. Waterman fund, and authors thank the Waterman fund for project consumables and funding. The authors thank Dr. Roeland Hancock and Mr. Alexander Forrence at the BrainWorks facility of the Wu Tsai Institute (WTI) at Yale University for their support and collaboration, including access to the motion capture and immersive laboratory facilities. This work was supported by the National Science Foundation (NSF) under grant no. 2427947 and grant no. 2644703.